\documentclass[10pt,conference]{IEEEtran}   

\usepackage{cite}
\usepackage{graphicx}
\usepackage{amsmath}
\usepackage{url}
\usepackage{balance}
\usepackage{comment}
\begin{document}



\title{Towards Reliable Evaluation of \\ AI Systems for Code}

\author{\IEEEauthorblockN{Ali Asgari}
\IEEEauthorblockA{Delft University of Technology, The Netherlands\\
a.asgari-2@tudelft.nl\\[2pt]
Advisors: Annibale Panichella, Arie van Deursen, Mitchell Olsthoorn}}

\maketitle

\begin{center}
\small\textit{Accepted at the ICSE 2027 Doctoral Symposium.}
\end{center}


\begin{abstract}

AI systems for code, from large language models (LLMs) to autonomous agents, are increasingly used in software development.  As these systems take on more software engineering tasks, evaluation becomes essential to assess their reliability and robustness. Without proper evaluation, incorrect code or patches may introduce defects, security vulnerabilities, and unexpected behavior. However, this remains challenging and costly because benchmarks are large, and tasks may require repeated agent runs and test suite execution. Another challenge is that reported success rates may be affected by memorization of public benchmarks, raising concerns about these systems' robustness. This PhD research studies the evaluation of AI systems for code, focusing on robustness testing and reducing evaluation cost as two open problems the industry currently faces. Our results show that test selection can reduce the cost of success-rate estimation and early failure detection under a limited budget, while combining metamorphic testing and negative log-likelihood (NLL) can detect memorization and assess the AI system's robustness. Our next steps extend test selection to SWE generative coding agents and focus on combining it with metamorphic testing.

\end{abstract}


\section{Introduction}

The software industry is moving toward integrating AI into its systems to benefit from automation, faster software development, and reduced costs \cite{gao2025current, nguyen2025generative}.
Companies use different generations of AI models, DNNs, LLMs, and, more recently, AI agents and multi-agent systems. Agent-based systems have become less dependent on humans for decision-making, can be considered autonomous, and can access external tools \cite{rizk2018decision}. These AI systems cover a wide range of software engineering tasks, including code generation, test generation, bug detection, and program repair \cite{hou2024large, zhang2026survey}. However, despite these advancements, this integration and migration toward AI have introduced new challenges \cite{hasan2026empirical}, which many prior studies have addressed in domain-specific and challenge-specific ways for example, security  \cite{deng2025ai,zou2025security}
, Ethics \& governance \cite{gabriel2025we,kolt2025governing}, Foundations \& effectiveness of multi-Agent AI systems (MAS) \cite{tian2025outlook} 
, and Design \& applications \cite{mo2025interactive,cemri2026multi}. To better understand these challenges and identify the open problems to target, we conducted a large-scale study of developer discussions and built a taxonomy of AI agent challenges; one major challenge we identified is runtime reliability and operational robustness, which motivates the need to study evaluation and testing techniques for AI systems. Through our collaboration with JetBrains, we further explored the practical difficulties of evaluating these systems and identified two important research problems. Both problems make runtime reliability and operational robustness harder to assess. 

\begin{itemize}
\item \textbf{Robustness testing and memorization.} Popular benchmarks are public and may already be part of the pre-training data for large language models. As a result, strong performance and high success rates may reflect memorization rather than reasoning ability 
\cite{ramos2025large,liang2026swe}.

\item  \textbf{Reducing the evaluation cost.} Evaluating large benchmarks can require significant time and cost \cite{yang2024swe}. Models are becoming larger and more complex, inference demands are increasing, and tasks vary widely \cite{deng2025swe}. In addition, valid evaluation usually requires multiple runs to avoid random results. For tasks such as code generation and automated program repair, evaluating model performance requires more than multiple runs; each run also requires running the test suite to evaluate results or patches, which further increases time and cost as models, tasks, and tests become more complex \cite{badertdinov2026swe, aleithan2025revisiting}. 

\end{itemize}

This PhD research focuses on applying and improving robustness testing and test selection to evaluate AI systems for code. We aim to detect potential memorization and reduce evaluation costs while targeting accurate success-rate estimation and effective early failure detection.

\section{Related Work}

\textbf{Memorization in Code Models.} This concept is similar to the overtraining challenge deep learning systems used to face. Still, because the separation between training and test sets is less clear for complex AI systems like LLMs, this challenge remains, but in a more complex form, and we need more creative approaches to detect memorization. Ramos et al.\cite{ramos2025large} studied negative log-likelihood (NLL) and n-gram accuracy to detect memorization and reported more evidence of memorization for older code models and less for newer ones.  \cite{kong2025demystifying} proposed a testing framework for detecting memorization in automatic program repair using code mutations and ground-truth matching. However, these techniques were primarily applied to deep learning image classification systems. We tried to extend these test-selection techniques to code-related tasks and more complex AI systems such as LLMs and AI agents \cite{asgari2026test}.

\textbf{Test Selection for Evaluating AI Systems.} To reduce the cost of evaluating software systems, researchers have studied test-suite minimization, selection, and prioritization in traditional software engineering~\cite{yoo2012regression}. More recently, these techniques have been extended to deep learning systems, but they still need to be applied to more complex AI systems \cite{asgari2025adaptive}. Li et al.\cite{li2019boosting} studied the use of hidden-layer representations to estimate the system's operational accuracy. Guerriero et al. \cite{guerriero2024deepsample} introduced probabilistic sampling strategies for accurate performance estimation and failure discovery in deep learning image classification systems using output prediction features. Other approaches, such as DeepGini~\cite{feng2020deepgini}, prioritize inputs with a higher probability of failure.  On the other hand, we moved toward using metamorphic transformations \cite{segura2016survey} for deep code models, which evaluate robustness by transforming the syntax or abstract syntax tree (AST) of input code without altering its semantics.



\section{Prior Results}
\textbf{Developer Challenges in AI Agent Systems.}
To understand the challenges of AI systems and potential research gaps we can target, we analyzed 3191 Stack Overflow questions and 64,098 GitHub issues from 18 popular agent repositories using LDA topic modeling ~\cite{asgari2026challenges}, resulting in a taxonomy of five challenge families. We focus on runtime reliability and operational robustness, one of the five families, which suggests the need for more practical evaluations of AI systems that cover runtime failures, crashes, exceptions, and long-running execution while accounting for potential cost. These challenges are 21.57\% of our mined Stack Overflow posts and 16.28\% of the sampled GitHub issues, suggesting developer difficulties with evaluation. These failures may reflect the immaturity of rapidly evolving AI systems, insufficient testing practices, or limitations in existing evaluation techniques. This makes studying ways to reduce evaluation cost and apply robustness testing techniques essential for AI systems, and it motivates our subsequent research directions.

\textbf{Metamorphic Testing for Program Repair.}
To study the robustness evaluation of code models, we started with a systematic review of 45 papers~\cite{asgari2026metamorphic} focused on metamorphic transformations for AI code systems. We categorized different kinds of transformations and studied 121 semantics-preserving transformations used to test the code models. Our findings suggest metamorphic transformations can help detect potential memorization. We also noticed that coding generative models and tasks such as program repair are rarely studied. We used these findings to apply metamorphic testing to detect memorization. We applied transformations to Defect4J and GitBug-Java and evaluated seven LLMs ~\cite{de2026metamorphic} on both original and transformed benchmarks.  Our results show that all evaluated LLMs saw a drop in repair success rate from 4.1\% for GPT-4o to 15.98\% for Llama-3.1, and that the drop correlated strongly with the models' negative log-likelihood on the original benchmarks. Our findings show that using MT alongside NLL is a strong approach to detect memorization and data leakage in code models on public benchmarks, and we show that some of the reported improvement in success rate is mostly due to potential memorization, which challenges the robustness of these AI systems. 

\textbf{Test Selection for LLMs for Code.}
One lesson from our metamorphic testing experiments was that evaluation is costly. To reduce the cost of evaluation, we adapted DNN test-selection methods (benefiting from output prediction features) for LLMs for code. We extended them with six statistical sampling methods (13 approaches in total).
We evaluated 17 fine-tuned models across clone, vulnerability, and technical debt detection.  We focused on both operational accuracy estimation and early failure detection within the same budget\cite{guerriero2024deepsample, asgari2025adaptive}. With a budget of 200 test inputs, the best test input selector estimated model accuracy within 1.9-2.8 percentage points (RMSE), reducing estimation error by up to  38\% compared to random selection. And for failure detection, the best selectors could detect up to 2.4$\times$ more failures than random selection. The new approaches we introduced achieved statistically significant improvements in accuracy estimation, and for early failure detection, they competed with the best state-of-the-art DNN test selection techniques\cite{asgari2026test}. However, the results suggest that findings from prior papers can be partially transferred from DNNs to LLMs for code, but selecting a good test-selection approach requires considering the objective and priority. Our results also show that test selection can reduce evaluation costs and motivate extending these techniques to more complex coding agents.

\section{Future Plan}

\textbf{Task Selection for Generative Coding Agents.}

Our prior work on test selection relied on output predictive features such as logits and confidence scores, which may be unavailable for AI agents built on closed-source LLMs. Also, for each benchmark, our prior approaches required running each agent on the tasks to extract output predictive features, which were effective for unlabeled data and reduced labeling costs. But now we want to move toward black-box test-selection strategies for coding agent benchmarks such as SWE-bench and SWE-pro without requiring agent execution. This means selecting tasks for coding agents to reduce cost, enabling early failure detection and success-rate estimation using only a subset of tasks, not all of them, within a benchmark. We will evaluate our task selection approaches on multiple benchmarks and agents, with budgets scaled to each benchmark’s size. We will measure success-rate estimation error and the number of failures detected and compare approaches using the Friedman test followed by Nemenyi post-hoc comparisons.


\textbf{Test Selection for Metamorphic Testing.}
Metamorphic transformations can help test robustness and detect memorization, but they also increase evaluation costs because they require running AI systems on both original and transformed inputs. We will focus on a subset of inputs, or tasks, most likely to have been memorized; this way, we do metamorphic testing on the most informative inputs rather than the entire benchmark. For evaluation, we will compare results from selected inputs with those from applying transformations to the full benchmark and from random selection. We will also investigate whether output predictive features, such as confidence scores and NLL, can help identify potentially memorized inputs and whether the observed success-rate degradation correlates with these measures.



\section{Expected Contributions}

The expected contributions include an empirical taxonomy of the challenges developers face when building AI agent systems~\cite{asgari2026challenges}.  Metamorphic testing approaches to detect potential memorization in AI systems for code~\cite{asgari2026metamorphic,de2026metamorphic}. Test selection techniques to reduce the cost of evaluating AI systems for code, from LLMs for code~\cite{asgari2026test} to black-box task selection for generative coding agents. Finally, we investigate approaches that combine test selection with metamorphic testing.

\section*{Acknowledgments}
This work was conducted as part of the AI for Software Engineering (AI4SE) collaboration between JetBrains and Delft University of Technology. The authors gratefully acknowledge the financial support provided by JetBrains, which made this research possible.

\bibliographystyle{IEEEtran}
\bibliography{Ref}

@article{rizk2018decision,
  title={Decision making in multiagent systems: A survey},
  author={Rizk, Yara and Awad, Mariette and Tunstel, Edward W},
  journal={IEEE Transactions on Cognitive and Developmental Systems},
  volume={10},
  number={3},
  pages={514--529},
  year={2018},
  publisher={IEEE}
}

@article{gao2025current,
  title={The current challenges of software engineering in the era of large language models},
  author={Gao, Cuiyun and Hu, Xing and Gao, Shan and Xia, Xin and Jin, Zhi},
  journal={ACM Transactions on Software Engineering and Methodology},
  volume={34},
  number={5},
  pages={1--30},
  year={2025},
  publisher={ACM, New York, NY}
}

@article{nguyen2025generative,
  title={Generative artificial intelligence for software engineering—A research agenda},
  author={Nguyen-Duc, Anh and Cabrero-Daniel, Beatriz and Przybylek, Adam and Arora, Chetan and Khanna, Dron and Herda, Tomas and Rafiq, Usman and Melegati, Jorge and Guerra, Eduardo and Kemell, Kai-Kristian and others},
  journal={Software: Practice and Experience},
  volume={55},
  number={11},
  pages={1806--1843},
  year={2025},
  publisher={Wiley Online Library}
}

@article{hou2024large,
  title={Large language models for software engineering: A systematic literature review},
  author={Hou, Xinyi and Zhao, Yanjie and Liu, Yue and Yang, Zhou and Wang, Kailong and Li, Li and Luo, Xiapu and Lo, David and Grundy, John and Wang, Haoyu},
  journal={ACM Transactions on Software Engineering and Methodology},
  volume={33},
  number={8},
  pages={1--79},
  year={2024},
  publisher={ACM, New York, NY}
}

@article{zhang2026survey,
  title={A survey on large language models for software engineering},
  author={Zhang, Quanjun and Fang, Chunrong and Xie, Yang and Zhang, Yaxin and Yu, Shengcheng and Sun, Weisong and Yang, Yun and Chen, Zhenyu},
  journal={Science China Information Sciences},
  volume={69},
  number={4},
  pages={141102},
  year={2026},
  publisher={Springer}
}

@article{hasan2026empirical,
  title={An empirical study of testing practices in open source AI agent frameworks and agentic applications},
  author={Hasan, Mohammed Mehedi and Li, Hao and Fallahzadeh, Emad and Rajbahadur, Gopi Krishnan and Adams, Bram and Hassan, Ahmed E},
  journal={Empirical Software Engineering},
  volume={31},
  number={5},
  pages={124},
  year={2026},
  publisher={Springer}
}

@article{yang2024swe,
  title={Swe-agent: Agent-computer interfaces enable automated software engineering},
  author={Yang, John and Jimenez, Carlos and Wettig, Alexander and Lieret, Kilian and Yao, Shunyu and Narasimhan, Karthik and Press, Ofir},
  journal={Advances in Neural Information Processing Systems},
  volume={37},
  pages={50528--50652},
  year={2024}
}

@article{deng2025swe,
  title={Swe-bench pro: Can ai agents solve long-horizon software engineering tasks?},
  author={Deng, Xiang and Da, Jeff and Pan, Edwin and He, Yannis Yiming and Ide, Charles and Garg, Kanak and Lauffer, Niklas and Park, Andrew and Pasari, Nitin and Rane, Chetan and others},
  journal={arXiv preprint arXiv:2509.16941},
  year={2025}
}

@inproceedings{ramos2025large,
  title={Are large language models memorizing bug benchmarks?},
  author={Ramos, Daniel and Mamede, Claudia and Jain, Kush and Canelas, Paulo and Gamboa, Catarina and Le Goues, Claire},
  booktitle={2025 IEEE/ACM International Workshop on Large Language Models for Code (LLM4Code)},
  pages={1--8},
  year={2025},
  organization={IEEE}
}

@inproceedings{liang2026swe,
  title={The swe-bench illusion: When state-of-the-art llms remember instead of reason},
  author={Liang, Shanchao and Garg, Spandan and Moghaddam, Roshanak Zilouchian},
  booktitle={Proceedings of the IEEE/ACM 48th International Conference on Software Engineering: Software Engineering in Practice},
  pages={395--405},
  year={2026}
}

@article{badertdinov2026swe,
  title={Swe-rebench: An automated pipeline for task collection and decontaminated evaluation of software engineering agents},
  author={Badertdinov, Ibragim and Golubev, Alexander and Nekrashevich, Maksim and Shevtsov, Anton and Karasik, Simon and Andriushchenko, Andrei and Trofimova, Maria and Litvintseva, Daria and Yangel, Boris},
  journal={Advances in Neural Information Processing Systems},
  volume={38},
  year={2026}
}

@inproceedings{aleithan2025revisiting,
  title={Revisiting swe-bench: On the importance of data quality for llm-based code models},
  author={Aleithan, Reem},
  booktitle={2025 IEEE/ACM 47th International Conference on Software Engineering: Companion Proceedings (ICSE-Companion)},
  pages={235--236},
  year={2025},
  organization={IEEE}
}

@article{cemri2026multi,
  title={Why do multi-agent llm systems fail?},
  author={Cemri, Mert and Pan, Melissa Z and Yang, Shuyi and Agrawal, Lakshya A and Chopra, Bhavya and Tiwari, Rishabh and Keutzer, Kurt and Parameswaran, Aditya and Klein, Dan and Ramchandran, Kannan and others},
  journal={Advances in Neural Information Processing Systems},
  volume={38},
  year={2026}
}

@article{deng2025ai,
  title={Ai agents under threat: A survey of key security challenges and future pathways},
  author={Deng, Zehang and Guo, Yongjian and Han, Changzhou and Ma, Wanlun and Xiong, Junwu and Wen, Sheng and Xiang, Yang},
  journal={ACM Computing Surveys},
  volume={57},
  number={7},
  pages={1--36},
  year={2025},
  publisher={ACM New York, NY}
}

@article{zou2025security,
  title={Security challenges in ai agent deployment: Insights from a large scale public competition},
  author={Zou, Andy and Lin, Maxwell and Jones, Eliot and Nowak, Micha and Dziemian, Mateusz and Winter, Nick and Grattan, Alexander and Nathanael, Valent and Croft, Ayla and Davies, Xander and others},
  journal={arXiv preprint arXiv:2507.20526},
  year={2025}
}

@article{de2025open,
  title={Open challenges in multi-agent security: Towards secure systems of interacting ai agents},
  author={de Witt, Christian Schroeder},
  journal={arXiv preprint arXiv:2505.02077},
  year={2025}
}

@article{gabriel2025we,
  title={We need a new ethics for a world of AI agents},
  author={Gabriel, Iason and Keeling, Geoff and Manzini, Arianna and Evans, James},
  journal={arXiv preprint arXiv:2509.10289},
  year={2025}
}

@article{mo2025interactive,
  title={Interactive AI agent for code refactoring assistance: A study on decision-making strategies and human-agent collaboration effectiveness},
  author={Mo, Tianjun and Jiang, Ziyi and Zheng, Qichang},
  journal={Academia Nexus Journal},
  volume={4},
  number={1},
  year={2025}
}

@article{du2021survey,
  title={A survey on multi-agent deep reinforcement learning: from the perspective of challenges and applications},
  author={Du, Wei and Ding, Shifei},
  journal={Artificial Intelligence Review},
  volume={54},
  number={5},
  pages={3215--3238},
  year={2021},
  publisher={Springer}
}

@article{tian2025outlook,
  title={An outlook on the opportunities and challenges of multi-agent ai systems},
  author={Tian, Fangqiao and Luo, An and Du, Jin and Xian, Xun and Specht, Robert and Wang, Ganghua and Bi, Xuan and Zhou, Jiawei and Kundu, Ashish and Srinivasa, Jayanth and others},
  journal={arXiv preprint arXiv:2505.18397},
  year={2025}
}

@article{kolt2025governing,
  title={Governing AI agents},
  author={Kolt, Noam},
  journal={arXiv preprint arXiv:2501.07913},
  year={2025}
}

@article{asgari2026challenges,
  title={What challenges do developers face in AI agent systems? an empirical study on stack overflow \& github issues},
  author={Asgari, Ali and Panichella, Annibale and Derakhshanfar, Pouria and Olsthoorn, Mitchell},
  journal={Journal of Systems and Software},
  pages={113108},
  year={2026},
  publisher={Elsevier}
}

@article{yoo2012regression,
  author  = {Yoo, Shin and Harman, Mark},
  title   = {Regression Testing Minimization, Selection and Prioritization: A Survey},
  journal = {Software Testing, Verification and Reliability},
  volume  = {22},
  number  = {2},
  pages   = {67--120},
  year    = {2012},
  doi     = {10.1002/stv.430}
}

@inproceedings{guerriero2024deepsample,
  title={{DeepSample: DNN sampling-based testing for operational accuracy assessment}},
  author={Guerriero, Antonio and Pietrantuono, Roberto and Russo, Stefano},
  booktitle={Proceedings of the IEEE/ACM 46th International Conference on Software Engineering (ICSE)},
  publisher={ACM},
  pages={1--12},
  year={2024}
}

@inproceedings{li2019boosting,
  title={Boosting operational DNN testing efficiency through conditioning},
  author={Li, Zenan and Ma, Xiaoxing and Xu, Chang and Cao, Chun and Xu, Jingwei and L{\"u}, Jian},
  booktitle={Proceedings of the 2019 27th ACM Joint meeting on European software engineering conference and symposium on the foundations of software engineering},
  pages={499--509},
  year={2019}
}

@inproceedings{feng2020deepgini,
  title={Deepgini: prioritizing massive tests to enhance the robustness of deep neural networks},
  author={Feng, Yang and Shi, Qingkai and Gao, Xinyu and Wan, Jun and Fang, Chunrong and Chen, Zhenyu},
  booktitle={Proceedings of the 29th ACM SIGSOFT international symposium on software testing and analysis},
  pages={177--188},
  year={2020}
}

@inproceedings{asgari2025adaptive,
  title={Adaptive Probabilistic Operational Testing for Large Language Models Evaluation},
  author={Asgari, Ali and Guerriero, Antonio and Pietrantuono, Roberto and Russo, Stefano},
  booktitle={2025 IEEE/ACM International Conference on Automation of Software Test (AST)},
  pages={103--113},
  year={2025},
  organization={IEEE}
}

@article{kong2025demystifying,
  title={Demystifying memorization in llm-based program repair via a general hypothesis testing framework},
  author={Kong, Jiaolong and Xie, Xiaofei and Liu, Shangqing},
  journal={Proceedings of the ACM on Software Engineering},
  volume={2},
  number={FSE},
  pages={2712--2734},
  year={2025},
  publisher={ACM, New York, NY, USA}
}

@article{segura2016survey,
  title={A survey on metamorphic testing},
  author={Segura, Sergio and Fraser, Gordon and Sanchez, Ana B and Ruiz-Cort{\'e}s, Antonio},
  journal={IEEE Transactions on software engineering},
  volume={42},
  number={9},
  pages={805--824},
  year={2016},
  publisher={IEEE}
}

@article{asgari2026test,
  title={Test Case Selection for Deep Neural Networks: A Replication Study on LLMs for Code (Replicability Study)},
  author={Asgari, Ali and Olsthoorn, Mitchell and Panichella, Annibale},
  journal={Proceedings of the ACM on Software Engineering},
  volume={3},
  number={ISSTA},
  pages={3316--3339},
  year={2026},
  publisher={ACM, New York, NY, USA}
}

@article{de2026metamorphic,
  title={A Metamorphic Testing Approach to Diagnosing Memorization in LLM-Based Program Repair},
  author={De Koning, Milan and Asgari, Ali and Derakhshanfar, Pouria and Panichella, Annibale},
  journal={arXiv preprint arXiv:2604.21579},
  year={2026}
}

@article{asgari2026metamorphic,
  title={Metamorphic testing of deep code models: A systematic literature review},
  author={Asgari, Ali and Koning, Milan de and Derakhshanfar, Pouria and Panichella, Annibale},
  journal={ACM Transactions on Software Engineering and Methodology},
  volume={35},
  number={9},
  pages={1--54},
  year={2026},
  publisher={ACM, New York, NY}
}

\balance
\end{document}